\documentclass[submitting]{nst}

\usepackage{subfigure,dcolumn}
\usepackage[T2A,T1]{fontenc}
\usepackage[russian,english]{babel}

\usepackage{listings}
\newcommand{\invnb}{{nb}$^{-1}$}

\newcommand{\gev}{GeV/$c$}
\newcommand{\gevtwo}{GeV/$c^{2}$}

\newcommand{\jpsi}{\ensuremath{J/\psi}}
\newcommand{\pp}{$p$+$p$}

\newcommand{\pT}{\ensuremath{p_\mathrm{T}}}
\newcommand{\pTtwo}{\ensuremath{p_\mathrm{T}^{2}}}
\newcommand{\nsigmapi}{\ensuremath{\mathrm{n}\sigma_{\pi}}}

\newcommand{\deltaz}{\ensuremath{\Delta z}}
\newcommand{\deltay}{\ensuremath{\Delta y}}
\newcommand{\timeofflight}{\ensuremath{t_{\rm{tof}}}}	

\newcommand{\sNN}{$\sqrt{s_{_\mathrm{NN}}}$}
\newcommand{\AuAu}{Au+Au}
\newcommand{\raa}{$R_{\mathrm{AA}}$}

\newcommand{\ncoll}{$N_{\mathrm{coll}}$}
\newcommand{\npart}{$N_{\mathrm{part}}$}
\newcommand{\comment}[1]{}

\begin{document}

\title{\jpsi\ production at very low transverse momentum in \AuAu\ collisions at \sNN\ = 200 GeV \\ through the dimuon channel at STAR}

\author{The STAR Collaboration}


\noaffiliation

\makeatletter
\renewcommand{\frontmatter@author@produce@script}{%
  \begingroup
    \def\author##1{{\frontmatter@authorformat ##1\par}\smallskip}%
    \def\address##1{{\centering\frontmatter@affiliationfont ##1\par}}%
    \catcode"00A0=\active
    \begingroup\lccode`\~="00A0\relax
    \lowercase{\endgroup\def~}{\nobreakspace}%
    \author{
B.~E.~Aboona$^{61}$,
J.~Adam$^{20}$,
G.~Agakishiev$^{35}$,
I.~Aggarwal$^{47}$,
M.~M.~Aggarwal$^{47}$,
Z.~Ahammed$^{68}$,
A.~Aitbayev$^{35}$,
I.~Alekseev$^{6,43}$,
E.~Alpatov$^{43}$,
A.~K.~Alshammri$^{36}$
% ...
}

\address{\rm{(STAR Collaboration)}}

% ...
\address{$^{6}$Alikhanov Institute for Theoretical and Experimental Physics NRC "Kurchatov Institute", Moscow 117218}
% ...
\address{$^{20}$Czech Technical University in Prague, FNSPE, Prague 115 19, Czech Republic}
% ...
\address{$^{35}$Joint Institute for Nuclear Research, Dubna 141 980}
\address{$^{36}$Kent State University, Kent, Ohio 44242}
% ...
\address{$^{43}$National Research Nuclear University MEPhI, Moscow 115409}
% ...
\address{$^{47}$Panjab University, Chandigarh 160014, India}
% ...
\address{$^{61}$Texas A\&M University, College Station, Texas 77843}
% ...
\address{$^{68}$Variable Energy Cyclotron Centre, Kolkata 700064, India}
% ...
  \endgroup
}
\makeatother

\begin{abstract}
Enhancements of \jpsi\ production at very low transverse momentum ($p_{\rm T}$ < 0.2 GeV/$c$) above the expected yields from hadronic interactions have been observed in peripheral A+A collisions by the STAR experiment through the dielectron channel. They are widely interpreted as originating from coherent photon-nucleus interactions. In this paper, measurements of very low $p_{\rm T}$ \jpsi\ production in peripheral Au+Au collisions at $\sqrt{s_{{\rm NN}}}$ = 200 GeV through the dimuon decay channel are presented. Significant enhancements in \jpsi\ yields are observed, similar to previous dielectron results. The excess yields do not exhibit a strong dependence on collision centrality within uncertainties. Comparison to calculations based on the equivalent photon approximation slightly favors the scenario that only spectator nucleons participate in the coherent photon-nuclear interactions.
\end{abstract}


\maketitle

\section{Introduction}


Relativistic heavy-ion collisions generate strong electromagnetic (EM) fields, providing a unique environment for studying quantum chromodynamics (QCD) under the influence of strong EM fields. These EM fields can be represented by a flux of quasi-real photons, leading to photon-induced interactions~\cite{Fermi:1924tc,vonWeizsacker:1934nji, Williams:1934ad}. Heavy quarks, predominantly produced in the initial hard scatterings, traverse the entire evolution of the Quark Gluon Plasma (QGP), making them ideal probes of QGP properties. The \jpsi\ meson, a bound state of a $c\bar{c}$ pair, plays a crucial role in understanding the color screening effect in the QGP, where its suppression has long been regarded as a signature of deconfinement~\cite{Matsui:1986dk}. \jpsi\ mesons can be produced via photon-nucleus interactions through the exchange of at least two gluons, with the Pomeron exchange as the dominant process at high energies~\cite{Baur:2001jj, Bertulani:2005ru, Baltz:2007kq}. Such a process can occur either coherently, in which case the target nucleus remains intact, or incoherently, where the photon couples to individual nucleons or partons. In the coherent case, the produced \jpsi\ is characterized by its low transverse momentum ($p_{\rm T}\sim \hbar/R_{A}$, where $R_{A}$ is the nucleus radius), whereas in the incoherent case, the \jpsi\ is produced with a larger characteristic transverse momentum comparable to $\hbar/R_{N}$ where $R_{N}$ is the nucleon radius. Moreover, in the coherent photoproduction, one cannot distinguish between which incoming nucleus emits the photon and which acts as the target, resulting in an interference effect. Due to the negative parity of the \jpsi\ meson, the two interaction amplitudes have opposite signs, leading to destructive interference.

Traditionally, coherent photon-nucleus interactions are studied in ultra-peripheral collisions (UPCs), where hadronic interactions are absent because the impact parameter ($b$) exceeds twice the nuclear radius. However, such coherent photon-nucleus interactions have also been observed in hadronic heavy-ion collisions. In 2016, the ALICE experiment first reported significant excesses of \jpsi\ yield above the expectation of hadronic interactions with \pT\ < 0.3 \gev\ in the forward rapidity range of 2.5 < $y$ < 4 in peripheral Pb+Pb collisions at the center-of-mass energy per nucleon-nucleon pair (\sNN) of 2.76 TeV \cite{ALICE:2015mzu}. Subsequently, the STAR experiment reported excess yields of \jpsi\ production at very low \pT\ in \AuAu\ collisions at \sNN\ = 200 GeV and U+U collisions at \sNN\ = 193 GeV at mid-rapidity via the dielectron decay channel in 2019~\cite{STAR:2019yox}. In addition, the STAR experiment reported the \jpsi\ differential cross section $d \sigma / d t$, where $t$ represents the negative momentum transfer squared ($-t$ $\sim$ \pTtwo), which exhibited a strong similarity with that measured in UPCs, further supporting coherent photoproduction as the origin of the excess. Most recently, ALICE and LHCb experiments reported similar measurements in hadronic Pb+Pb collisions at \sNN\ = 5.02 TeV~\cite{ALICE:2022zso,LHCb:2021hoq}.

Understanding how coherence is maintained in photon-nucleus interactions during hadronic collisions involves several challenges. For example, these include identifying the roles of spectator and participant nucleons as photon sources and targets, determining how photon-nucleus cross sections change due to nucleons involved in hadronic interactions, and studying how the QGP medium affects the yields of photoproduced \jpsi. As mentioned above, the STAR experiment has reported on \jpsi\ photoproduction via the dielectron channel and compared the results with model calculations based on the equivalent photon approximation (EPA)~\cite{Zha:2017jch}. These model calculations consider either the whole nucleus or only the spectator nucleons as photon and Pomeron emitters, resulting in four different configurations. More precise measurements are essential to distinguish between these scenarios. Measurements via the dimuon channel in peripheral \AuAu\ collisions can provide complementary information to the dielectron results for photoproduction in hadronic heavy-ion collisions. Compared to the dielectron results, the dimuon measurement features different analysis methodologies due to diminished bremsstrahlung, decreased multiple scattering in the detector material, and reduced internal radiation. Additionally, the dimuon channel measurement uses different components of the STAR experiment for triggering on and identifying muons from \jpsi\ decays with different systematics.

In this paper, we focus on the measurements of very low \pT\ \jpsi\ production, reconstructed through the dimuon decay channel, in peripheral Au+Au collisions at \sNN\ = 200 GeV. \jpsi\ yields are presented as a function of \jpsi\ \pT, collision centrality and $-t$. In addition, \jpsi\ production at 0.2 < \pT\ < 6 \gev\ is also measured to study their modifications in the QGP created in hadronic heavy-ion collisions, which has been proposed as a sensitive probe to the QGP properties \cite{Matsui:1986dk,STAR:2019fge,CMS:2016mah, Chen:2026gka}. The paper is structured as follows: Section \ref{Sec:DetectorAndDataset} briefly describes the STAR detector and the dataset utilized. Event and track selection criteria and the analysis methods are discussed in Section \ref{Sec:DataAna}. Section \ref{sec:Results} presents the results, and compares them with previously published dielectron results as well as model calculations. A summary is given in Section \ref{Sec:Summary}.
\section{STAR detector and dataset} \label{Sec:DetectorAndDataset}

The Solenoidal Tracker at RHIC (STAR) experiment \cite{STAR:2002eio} features two subsystems crucial to this analysis: the Time Projection Chamber (TPC) \cite{Anderson:2003ur} and the Muon Telescope Detector (MTD) \cite{Ruan:2009ug}. The TPC is the main tracking detector and is used for track momentum reconstruction and particle identification (PID). The TPC has a full azimuthal acceptance and a pseudorapidity coverage of $|\eta|<1.0$. The MTD is built with Multi-gap Resistive Plate Chambers (MRPC) \cite{CerronZeballos:1995iy, Chen:2024aom}, with intrinsic timing resolution of about 100 ps, and intrinsic spatial resolutions of about 1.4 cm and 0.9 cm in the transverse and longitudinal directions with respect to the beam \cite{Yang:2014xta}. Located behind the iron return bars (called "backleg") of the STAR magnet, which is used as the hadron absorber, the MTD is used for triggering on and identifying muons from \jpsi\ decay. The MTD covers about 45\% of the azimuth within $|\eta|<0.5$, with gaps between its active sectors. For collisions at the center of STAR, backlegs equipped with five and three MRPC modules cover approximately $|\eta|<0.6$ and $|\eta|<0.3$, respectively.

Datasets used in this analysis were collected in 2014 and 2016 for Au+Au collisions at \sNN\ = 200 GeV at RHIC. They are based on the dimuon trigger provided by the MTD, and correspond to an integrated luminosity of 27 \invnb. The dimuon trigger required at least two MTD hits that fall within an online trigger timing window for selecting muon candidates.

\section{Data analysis} \label{Sec:DataAna}
\subsection{Event and Track Selections}

The event vertex was reconstructed using tracks in the TPC, and it was required to be within $\pm 100$ cm of the center of the STAR detector along the beam direction ($z$), and within 1.8 cm in the radial direction. Pileup events were identified and rejected if the vertex $z$ positions ($V_z$) determined by the TPC and the Vertex Position Detector (VPD) \cite{Llope:2014nva}, a fast detector resilient to out-of-bunch collisions, differed by more than 3 cm. Collision centrality was determined by matching the charged track multiplicity distribution in data to the Monte Carlo Glauber \cite{STAR:2008med} simulation. Here, only charged tracks within $|\eta| < 0.5$ and with distance of closest approach (DCA) to the event vertex of less than 3 cm were used. 

\subsection{Muon Identification and \jpsi\ reconstruction}

Tracks used for \jpsi\ reconstruction were required to have a DCA less than 1 cm to the event vertex to reduce contamination from decays. Since particles with low momenta are mostly absorbed by the material in front of the MTD, a minimum \pT\ of 1.3 \gev\ was required. Tracks were required to have $|\eta|<0.8$, taking into account the dependence of the MTD acceptance on the collision vertex position within the selected range of $|V_z|<100$ cm. The number of TPC hits used for track reconstruction was required to be at least 15 to ensure good momentum resolution, and its ratio to the maximum possible number of TPC hits along the track trajectory was required to be at least 0.52 to avoid split tracks.

To identify muon candidates, the ionization energy loss ($dE/dx$) measured in the TPC was used. Instead of $dE/dx$ itself, the normalized energy loss, \nsigmapi, was employed:
\begin{equation}
  \nsigmapi=\frac{1}{\sigma} \log \frac{\langle dE/dx\rangle^{\mathrm{Measured}}}{\langle dE/dx\rangle^{\mathrm{Theory}}_{\pi}},
  \label{eq:nsigmapi}
\end{equation}
where $\langle dE/dx\rangle^{\mathrm{Measured}}$ is the measured $dE/dx$, $\langle dE/dx\rangle^{\mathrm{Theory}}_{\pi}$ is the expected $dE/dx$ for pions based on the Bichsel function~\cite{Bichsel:2006cs}, and $\sigma$ is the $\log\langle dE/dx\rangle$ resolution. The \nsigmapi\ distribution follows a Gaussian distribution centered at 0 with a standard deviation of 1 for pions. Since muons are expected to exhibit approximately 0.5$\sigma$ higher energy loss than pions, a selection criterion of $-1\;\leq\;\nsigmapi\;\leq\;3$ was applied to identify muon candidates. To further reject background hadrons, muon candidate tracks in the TPC were required to match hits in the MTD that fired the dimuon trigger. The variables \deltay\ and \deltaz~\cite{Huang:2016mtd} were evaluated in the local coordinate system of the matched MTD module. They denote the differences, in centimeters, between the MTD hit and extrapolated track positions along the azimuthal and beam directions, respectively. Their resolutions, $\sigma_{\Delta y}$ and $\sigma_{\Delta z}$, are dominated by multiple Coulomb scattering in the absorber and decrease with increasing \pT. The requirements were $|\Delta y|<2\sigma_{\Delta y}$ and $|\Delta z|<2\sigma_{\Delta z}$ for $p_{\rm T}\leq3$ \gev. For higher \pT, both limits were relaxed to 2.5 times the corresponding resolution. $\Delta\timeofflight$ is determined as $\ensuremath{t_{\rm{tof,hit}}} - \ensuremath{t_{\rm{tof,track}}}$, where $\ensuremath{t_{\rm{tof}}}$ denotes the time spent by particles flying from the primary vertex to the MTD. $\ensuremath{t_{\rm{tof,hit}}}$ is determined using the VPD time (start) and the MTD time (end), while $\ensuremath{t_{\rm{tof,track}}}$ is the expected flight time obtained through track propagation. Taking into account differences in timing calibration between the 2014 and 2016 data sets, the thresholds of 0.75 ns for 2014 and 1.0 ns for 2016 were selected to balance muon efficiency and background rejection power.

\begin{figure*}[htbp]
\centering
\subfigure{
    \includegraphics[width=0.32\textwidth]{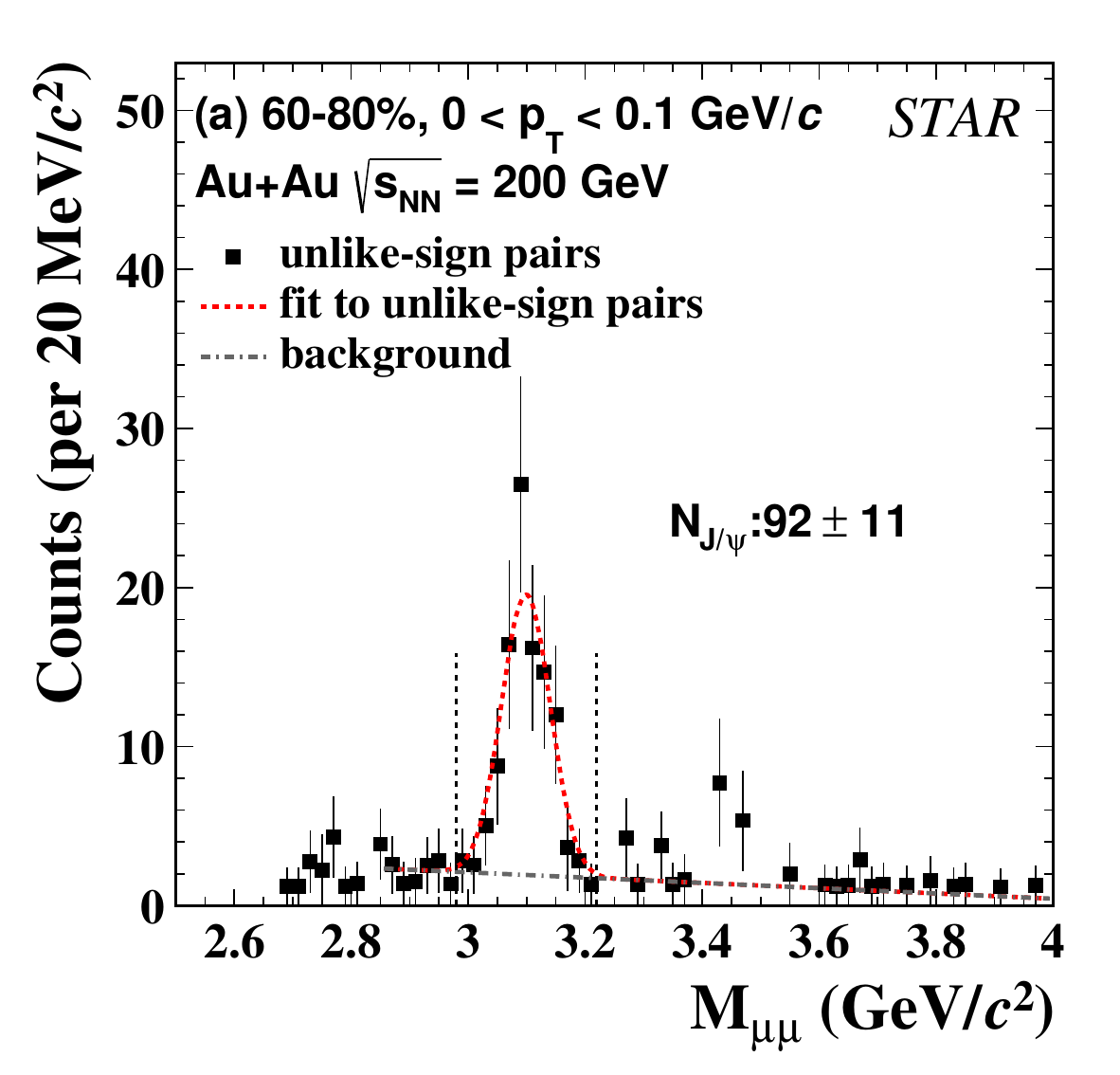}
}
\subfigure{
    \includegraphics[width=0.32\textwidth]{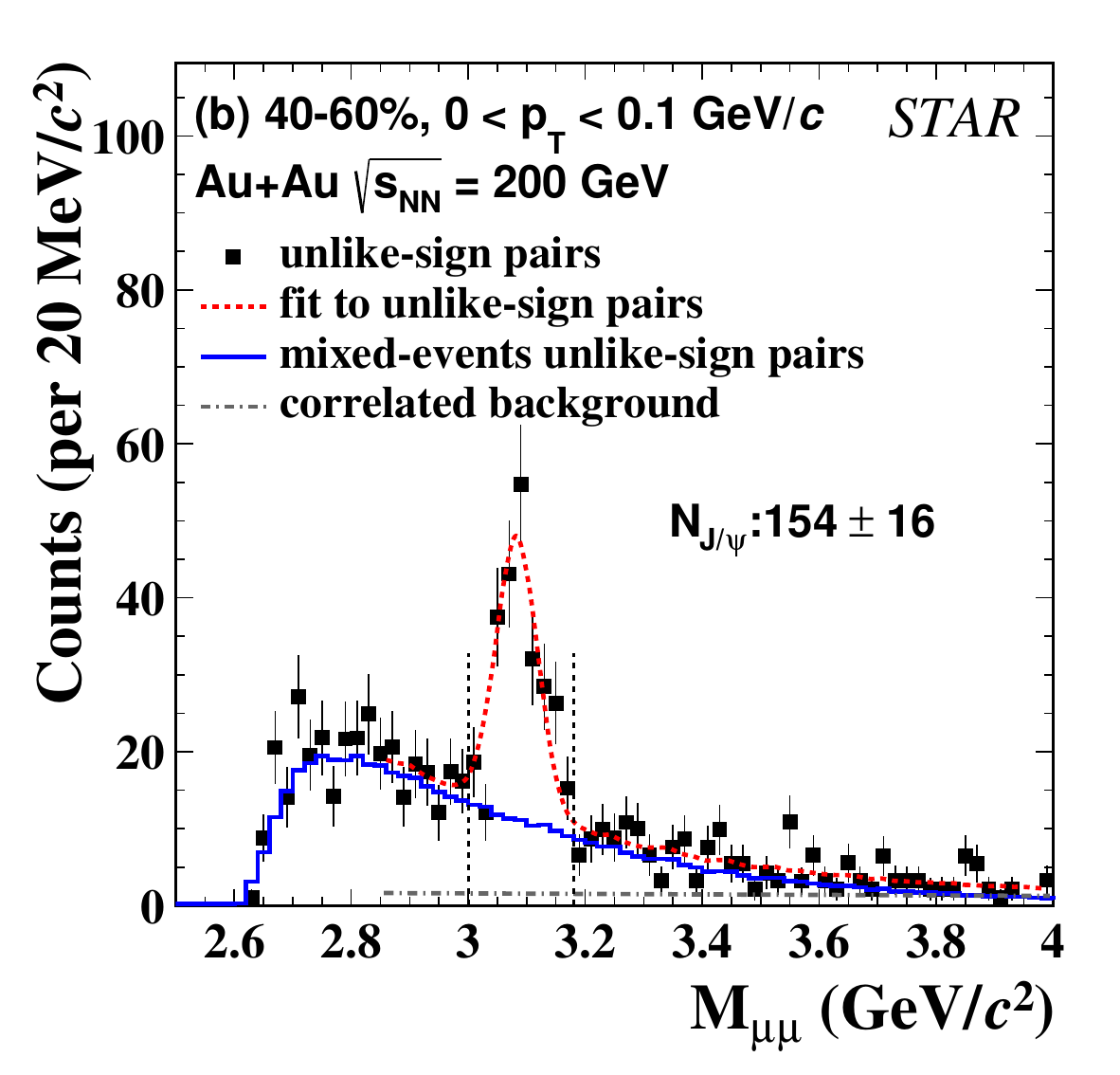}
}
\subfigure{
    \includegraphics[width=0.32\textwidth]{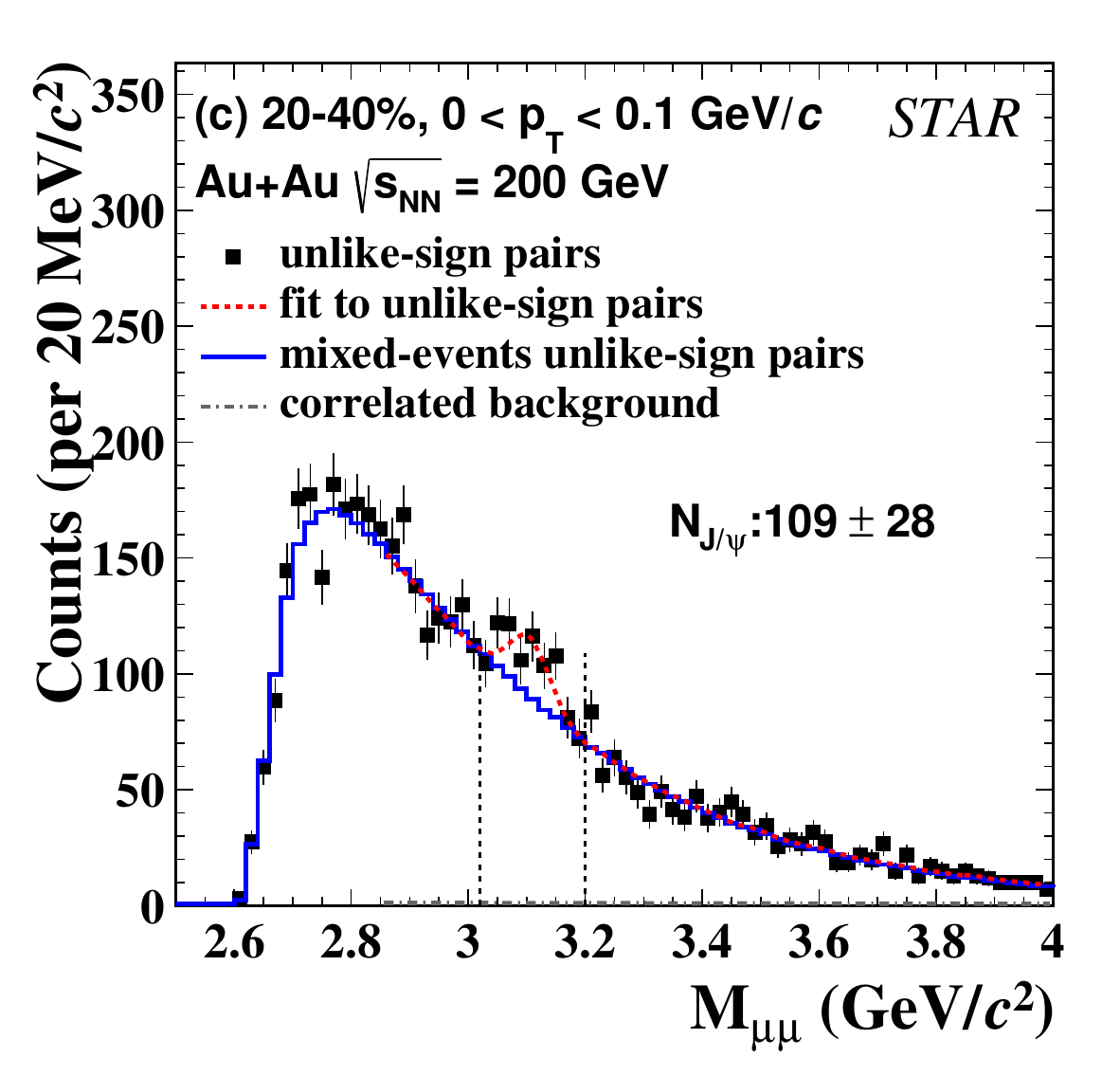}
}
\caption{Unlike-sign muon pair invariant mass distributions for 0 < \pT\ < 0.1 \gev\ in different centrality classes. The blue histograms indicate the mixed-event distributions for the combinatorial background. The red curves indicate the combined fits of signal and background using the maximum likelihood method. The gray lines in the middle and right (not visible due to its small magnitude) panels represent the correlated background from the fits.}
\label{fig:invMass}
\end{figure*}

\jpsi\ signal counts within the rapidity range of $|y| < 0.5$ were extracted from the invariant mass distributions of muon pairs with opposite charge signs (``unlike-sign'') in the same event. Figure \ref{fig:invMass} shows such same-event unlike-sign muon pair distributions (black solid square) for pair \pT\ below 0.1 \gev\ in 60-80\%, 40-60\% and 20-40\% centralities. To estimate the combinatorial background, scaled unlike-sign distributions from mixed events were used, shown as blue histograms in the figure. This method paired muons from distinct events, effectively removing correlations and significantly enhancing statistical precision. To ensure effective and appropriate mixing, each event was mixed with 20 other events in the same category. Specifically, the events were categorized into 16 groups within 0-80\% centrality and 20 groups according to $|V_{z}|$ within 100 cm. The scaling factor for the mixed-event unlike-sign distribution was determined by a linear fit to the ratio of like-sign distributions from same and mixed events within the pair mass window of 2.7 to 3.8 \gevtwo. The fit to the unlike-sign distribution in the same event employed the maximum likelihood method due to low statistics, and included the following components for most \pT\ and centrality bins: a Gaussian function representing the \jpsi\ signal, the mixed-event distribution for the combinatorial background, and a first-order polynomial function to describe the correlated background. The only exception was the bin of $p_{\rm T} < 0.1$ \gev\ in the 60-80\% centrality class, where no distinction was made between the combinatorial and correlated backgrounds, and a first-order polynomial function was used to model the total background, as shown in panel (a) of Fig. \ref{fig:invMass}. The Gaussian width of the \jpsi\ signal was fixed based on detector simulations tuned to match the track momentum resolution in data. The correlated background mainly arose from decays of correlated charm hadrons, Drell-Yan processes, and potential coherent photon-photon interactions. For \jpsi\ with \pT\ larger than 1 \gev, the fit range was $[2.5, 4.0]$ \gevtwo; for lower \pT\ bins, it was set to $[2.85, 4.0]$ \gevtwo\ due to kinematic limits. The raw \jpsi\ counts were obtained directly from the fits, which are shown as red curves in Fig. \ref{fig:invMass}.

\subsection{Efficiency Correction}
The reconstruction efficiency for muons included several components: the TPC tracking efficiency and acceptance, the MTD matching efficiency, the PID efficiency, and the MTD dimuon trigger efficiency. These efficiencies were estimated using a combination of the STAR standard embedding technique~\cite{STAR:2008med} and data-driven methods~\cite{STAR:2019fge}. In the embedding process, muons were generated with uniform distributions over the ranges 0 < \pT\ < 10 \gev, |$\eta$| < 0.8, and 0 < $\phi$ < 2$\pi$. These Monte Carlo (MC) particles were then passed through a GEANT3 \cite{Brun:1987ma} simulation of the STAR detector to model their interactions and energy losses within the TPC, after which the simulated signals were digitized and embedded into real data. The same reconstruction procedures applied to real data were used on these embedded events.

The TPC acceptance and tracking efficiency were derived from the embedding sample. Additional corrections to the TPC tracking efficiency were applied to account for tracking losses not reproduced by embedding.

The MTD matching efficiency was estimated by combining the MTD acceptance from the embedding sample with the intrinsic response efficiency from cosmic ray data~\cite{STAR:2019fge}. The MTD acceptance in the embedding sample was adjusted to account for inactive channels during data taking.

The \nsigmapi\ cut efficiency for the 2014 data was estimated using embedding. For the 2016 data, the \nsigmapi\ distributions of \jpsi{}-decay muons were fitted using a separate data-driven method. The efficiency was calculated as the fraction of the fitted distribution within $-1\leq\mathrm{n}\sigma_{\pi}\leq3$. The efficiencies of the \deltay\ and \deltaz\ cuts were estimated using embedding for both data sets.

The $\Delta t_{\mathrm{tof}}$ cut efficiency for both data sets was evaluated using a data-driven tag-and-probe method. Unlike-sign muon pairs were used to reconstruct the \jpsi\ signal. The tagged muon was required to satisfy $0\leq\mathrm{n}\sigma_{\pi}\leq3$ and $\Delta t_{\mathrm{tof}}\leq0.2$ (0) ns for the 2014 (2016) data. The probed muon was required to satisfy $-1\leq\mathrm{n}\sigma_{\pi}\leq3$, with no $\Delta t_{\mathrm{tof}}$ cut. Both muons satisfied the other track selection cuts. The efficiency was determined from the ratio of the extracted \jpsi\ yields with and without the nominal timing requirement imposed on the probed muon.

The MTD dimuon trigger efficiency was defined as the fraction of muons that meet the trigger criterion on the flight time. It was evaluated using the flight-time distribution extracted from \pp\ data collected in 2015. Given the low MTD occupancy even in 0-10\% central \AuAu\ collisions, the multiplicity differences between \pp\ and \AuAu\ collisions did not significantly impact the flight-time distribution. Hence, such distributions measured in \pp\ collisions with almost 100\% trigger efficiency could be used to estimate the trigger efficiency for \AuAu\ collisions.

\begin{figure}[htbp]
    \centering
    \includegraphics[width=0.95\hsize]{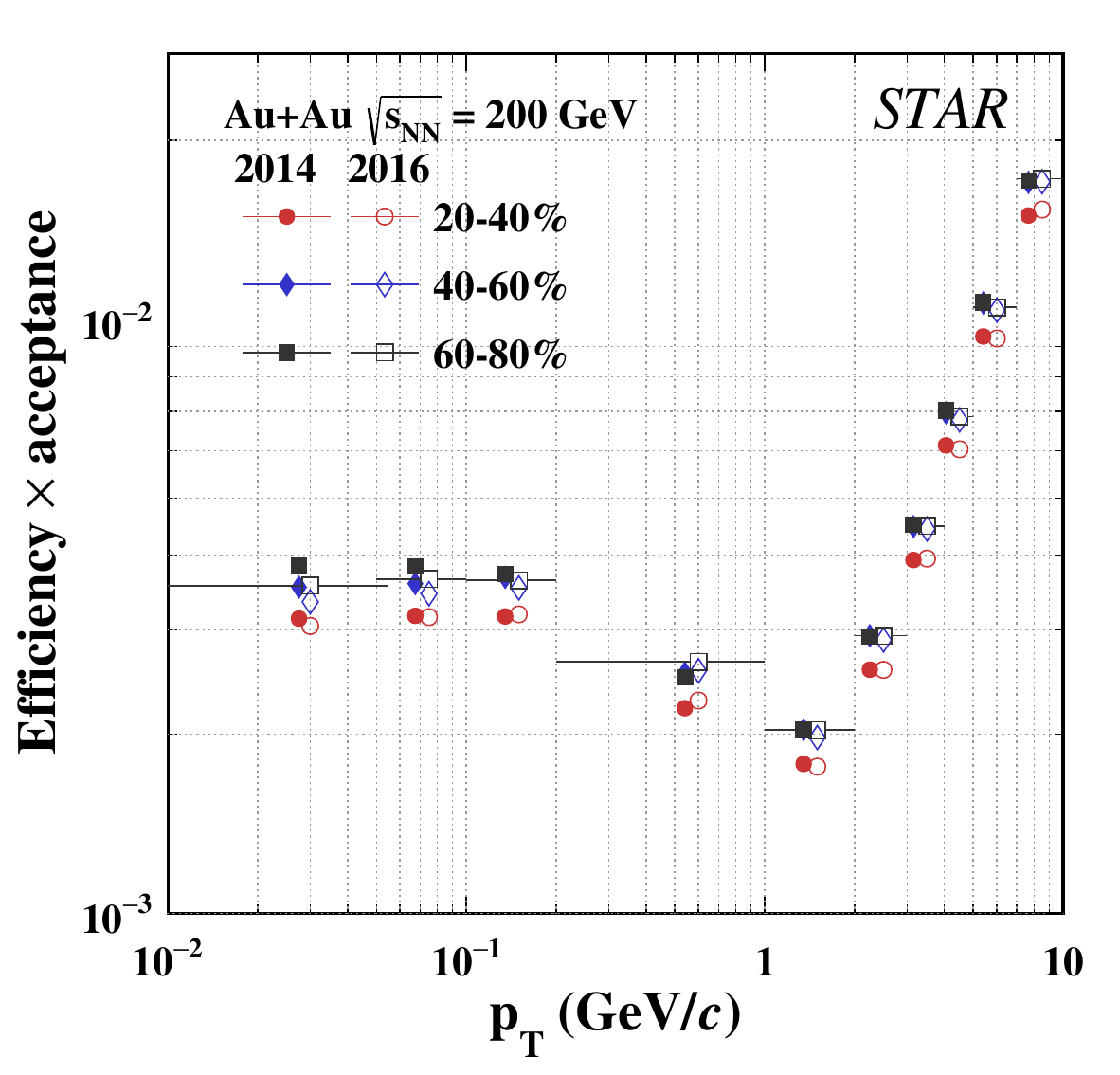}
    \caption{Efficiency and detector acceptance as a function of \jpsi\ \pT\ for different centralities from two datasets. Horizontal bars around open squares indicate bin widths. Data points from the 2014 dataset are displaced horizontally for better visibility.}
    \label{fig:pairEff_run14_run16}
\end{figure}

The \jpsi\ reconstruction efficiency was evaluated by folding the single muon efficiencies using a Toy Monte-Carlo (ToyMC) approach. In this approach, the input \jpsi\ was weighted with the Tsallis Blast Wave function in \pT, which is the fit to the published results \cite{STAR:2012wnc}, and with a uniform distribution within \(|y| < 0.5\) and \(0 < \phi < 2\pi\). The \jpsi\ was forced to decay into two muons following two-body decay kinematics. Since \jpsi\ with \pT\ lower than 0.2 \gev\ are expected to be dominated by coherent production, they were set to be transversely polarized to align with the characteristics of the transverse polarization of the incoming photons. The decay muons were further required to satisfy the same acceptance criteria as in data ( $p_{\mathrm{T}}^{\mu}$ > 1.3 \gev\ and $|\eta_{\mu}| < 0.8$). The daughter muons were then weighted by the single muon efficiencies in 3-D momentum space (\pT, $\eta$, $\phi$), and the pair efficiency was calculated by taking the ratio of the number of \jpsi\ before and after applying muon efficiencies. Figure \ref{fig:pairEff_run14_run16} shows the detector acceptance and \jpsi\ reconstruction efficiencies as a function of \jpsi\ \pT\ across various centrality bins in the 2014 and 2016 data sets, respectively.

\subsection{Systematic Uncertainty}
Several sources contributed to the systematic uncertainties of the measured \jpsi\ yields. For signal extraction, the normalization factors for the mixed-event background were adjusted by varying the fit range and changing the fit function from a first-order to a zeroth-order polynomial. For the fit process of the unlike-sign distribution, the fit range, the bin width of the invariant mass distributions, and the shape of the residual backgrounds were modified. Additionally, the bin-counting method was tried to obtain the raw \jpsi\ counts. The resulting systematic uncertainty in the signal extraction was quantified by the root mean square (RMS) of these variations.

For efficiencies evaluated based on the embedding sample, systematic uncertainties were estimated by simultaneously varying the corresponding analysis cuts in both the data analysis and the efficiency evaluation. For each variation, the corrected \jpsi\ yields were recalculated, and the Barlow method~\cite{barlow2002systematicerrorsfactsfictions} was applied to assess the statistical significance of the difference between the varied and default results:
\[
\Delta > \sqrt{|\sigma_{\mathrm{stat.,def}}^{2} - \sigma_{\mathrm{stat.,var}}^{2}|},
\]
where $\Delta$ denotes the absolute difference between the default and varied results, and $\sigma_{\mathrm{stat.,def}}$ and $\sigma_{\mathrm{stat.,var}}$ are their respective statistical uncertainties. 
Only statistically significant variations were included in the total systematic uncertainty. Efficiencies determined using the data-driven methods incorporate the statistical errors of the extracted efficiencies as systematic uncertainties. In addition, uncertainties for MTD response and trigger efficiencies followed the same estimation procedure as in \cite{STAR:2019fge}, and a global 10\% uncertainty in TPC tracking was included.

Given that the lower limit of the muon \pT\ is near the detection threshold of the MTD, variations on the limit were considered. Their effects on the corrected \jpsi\ yields, using the same Barlow check method, were taken as systematic uncertainties. Additionally, statistical uncertainties on the 3-D muon efficiencies used to extract the \jpsi\ reconstruction efficiency were propagated as a source of systematic uncertainties, labeled as ``3-D efficiency''.

The uncertainties associated with the additional TPC corrections were evaluated separately for the 2014 and 2016 data sets and propagated to the combined result as uncorrelated between runs. These contributions were included in the TPC tracking uncertainty.

Finally, all individual sources were combined in quadrature to obtain the total systematic uncertainties. Table \ref{tab:sys} lists all the individual and total systematic uncertainties for the \jpsi\ yields in the 60-80\% centrality class across three \pT\ ranges: 0.05-0.1, 0.2-1, and 4-5 \gev.

\begin{table}[!htb]
\caption{Individual and total systematic uncertainties for \jpsi\ \pT\ within 0.05-0.1, 0.2-1 and 4-5 \gev\ in 60-80\% centrality.}
\label{tab:sys}
\begin{tabular*}{8cm} {@{\extracolsep{\fill} } cccc}
\toprule
\multicolumn{1}{c}{}&\multicolumn{3}{c}{\jpsi\ \pT\ (\gev)} \\
\cmidrule(r){2-4}
Uncertainty sources & 0.05-0.1 & 0.2-1 & 4-5\\
\midrule
Signal extraction & 0.9\% & 3.7\% & 3.5\%\\
TPC tracking & 12.0\% & 14.8\% & 12.1\%\\
MTD matching & 9.1\% & 9.1\% & 5.8\%\\
Muon PID & 9.2\% & 7.6\% & 10.9\%\\
MTD triggering & 7.2\% & 7.2\% & 7.7\%\\
\pT\ cut & 7.1\% & 8.3\% & 7.6\%\\
3-D efficiency & 7.2\% & 2.1\% & 1.6\%\\
\hline
total & 21.6\% & 22.3\% & 20.8\%\\
\bottomrule
\end{tabular*}
\end{table}
                                         
\section{Results and Discussions}\label{sec:Results}
\begin{figure}[htbp]
    \centering
    \includegraphics[width=0.95\hsize]{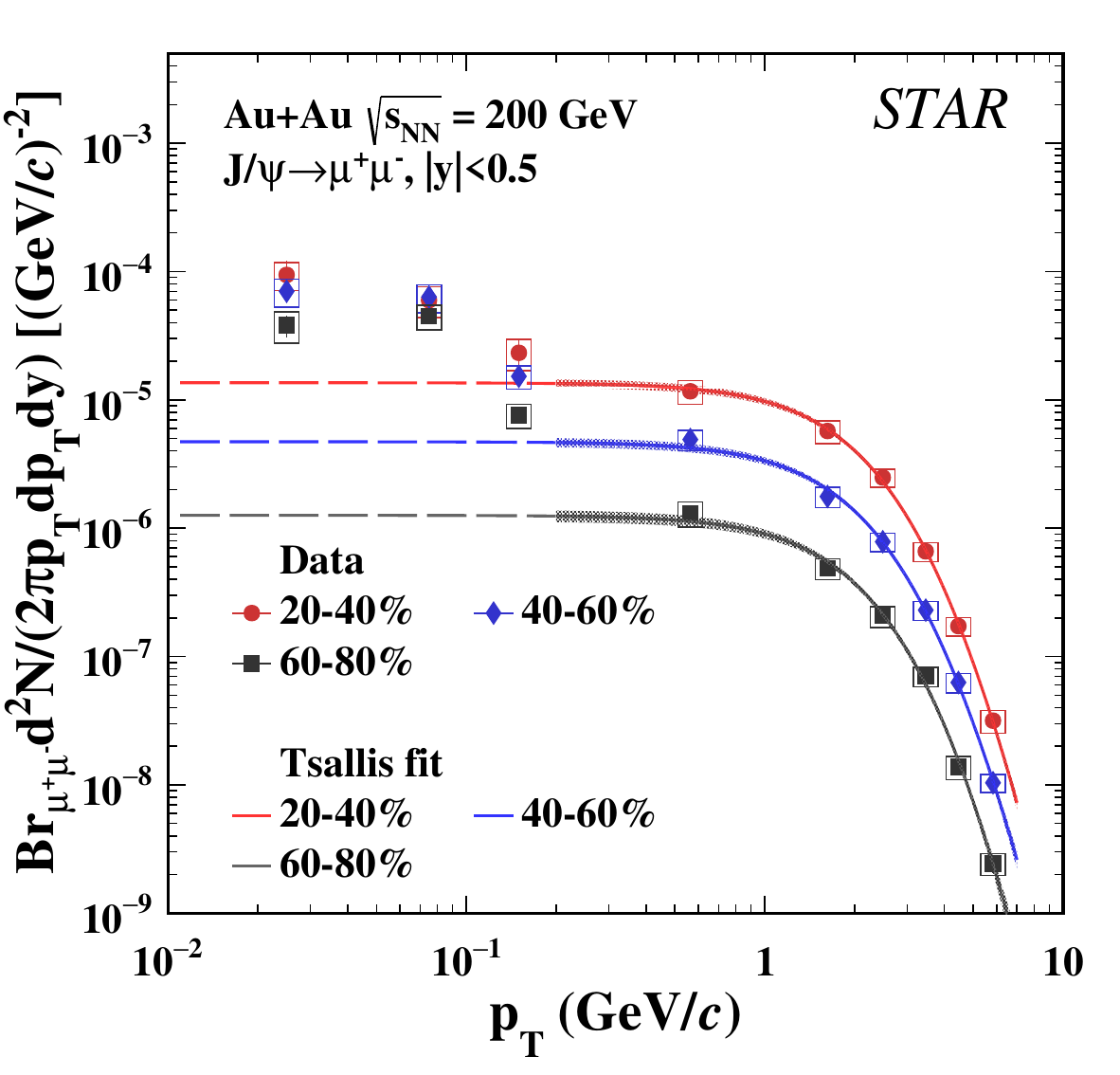}
    \caption{Invariant yields of \jpsi\ as a function of \pT\ for different centralities within $|y|<0.5$. The error bars depict the statistical uncertainties while the boxes represent the systematic uncertainties. Solid lines are fits to the measurements within the range of \pT\ > 0.2 \gev, while the dashed lines represent the fits extrapolated down to very low \pT. The bands around the solid lines show the fit uncertainties.}
    \label{fig:invyield_pt}
\end{figure}

Figure \ref{fig:invyield_pt} shows the invariant yields of \jpsi\ as a function of \pT\ within $|y|<0.5$ for centrality classes of 60-80\%, 40-60\%, and 20-40\% in \AuAu\ collisions at \sNN\ = 200 GeV, measured through the dimuon decay channel. To combine the results from the 2014 and 2016 datasets, they were treated as independent measurements and averaged using the inverse of the squared statistical uncertainties as weights. The data points were placed at \pT\ positions whose yields were equal to the average yields of each bin, as determined by~\cite{Lafferty:1994cj}:
\begin{equation}
f(p_{\mathrm{T}}^{\text{pos}})=\frac{\int_{p_{\mathrm{T}}^{\min }}^{p_{\mathrm{T}}^{\max }} f(p_{\mathrm{T}}) d p_{\mathrm{T}}}{p_{\mathrm{T}}^{\max }-p_{\mathrm{T}}^{\min }},
\label{eq:pTposition}
\end{equation}
where $f(p_{\mathrm{T}})$ is a function used to parameterize the \jpsi\ \pT\ distribution, $p_{\mathrm{T}}^{\text{pos}}$ is the desired \pT\ position, and $p_{\mathrm{T}}^{\min }$ and $p_{\mathrm{T}}^{\max }$ are the lower and upper limits of the bin. The functional form used was the Tsallis function \cite{Tsallis:1987eu, STAR:2006nmo}:
\begin{equation}
    f(p_{\mathrm{T}})=\frac{1}{2 \pi} \frac{d N}{d y} \frac{(n-1)(n-2)}{n C\left(n C+m_0(n-2)\right)}\left(1+\frac{m_{\rm T}-m_0}{n C}\right)^{-n},
\end{equation}
with $m_{\rm T} = \sqrt{p_T^2 + m_0^2}$ and $m_0$ representing the transverse mass and rest mass of \jpsi, respectively, while $n$ and $C$ are free parameters. The error bars on the data points depict statistical uncertainties, while systematic uncertainties are shown with boxes. The solid lines represent the Tsallis function fit to the \jpsi\ yields in the range of \pT\ > 0.2 \gev, which describes the data very well, while the dashed lines are the extrapolations of the fits down to 0.01 \gev. Significant enhancements for \pT\ < 0.2 \gev\ are observed with respect to the extrapolation of the fit, which represents the expected contribution from hadronic nuclear collisions. Such an enhancement in this very low \pT\ region is characteristic of coherent photonuclear production.

To quantify the modifications of the \jpsi\ yield in heavy-ion collisions with respect to that in \pp\ collisions, the nuclear modification factor (\raa) was used. It is defined as:
\begin{equation}
    R_{\mathrm{AA}}=\frac{1}{N_{\text {coll }}} \times \frac{\left(d N_{J / \psi} / d p_{\mathrm{T}}\right)_{\text{Au+Au}}}{\left(d N_{J / \psi} / d p_{\mathrm{T}}\right)_{p+p}},
\end{equation}
where $N_{\text {coll }}$ is the average number of nucleon-nucleon binary collisions for a given centrality class and estimated based on the Glauber model~\cite{STAR:2008med}, $\left(d N_{J / \psi} / d p_{\mathrm{T}}\right)_{\text{Au+Au}}$ is the \jpsi\ invariant yield in \AuAu\ collisions and $\left(d N_{J / \psi} / d p_{\mathrm{T}}\right)_{p+p}$ is the \jpsi\ invariant yield in \pp\ collisions. The \jpsi\ yield in \pp\ collisions at $\sqrt{s}=200$ GeV was obtained from the STAR measurement using the 2015 dataset within $|y|<0.5$~\cite{STAR:2021ppAu}. For $p_{\mathrm{T}}<0.2$ \gev, the reference for every \pT\ bin was derived as a fraction of the measured yield in $0<p_{\mathrm{T}}<0.5$ \gev, where the fraction was determined from a Tsallis fit to the measured spectrum. 

\begin{figure*}[htbp]
\centering
\subfigure{
    \includegraphics[width=0.32\textwidth]{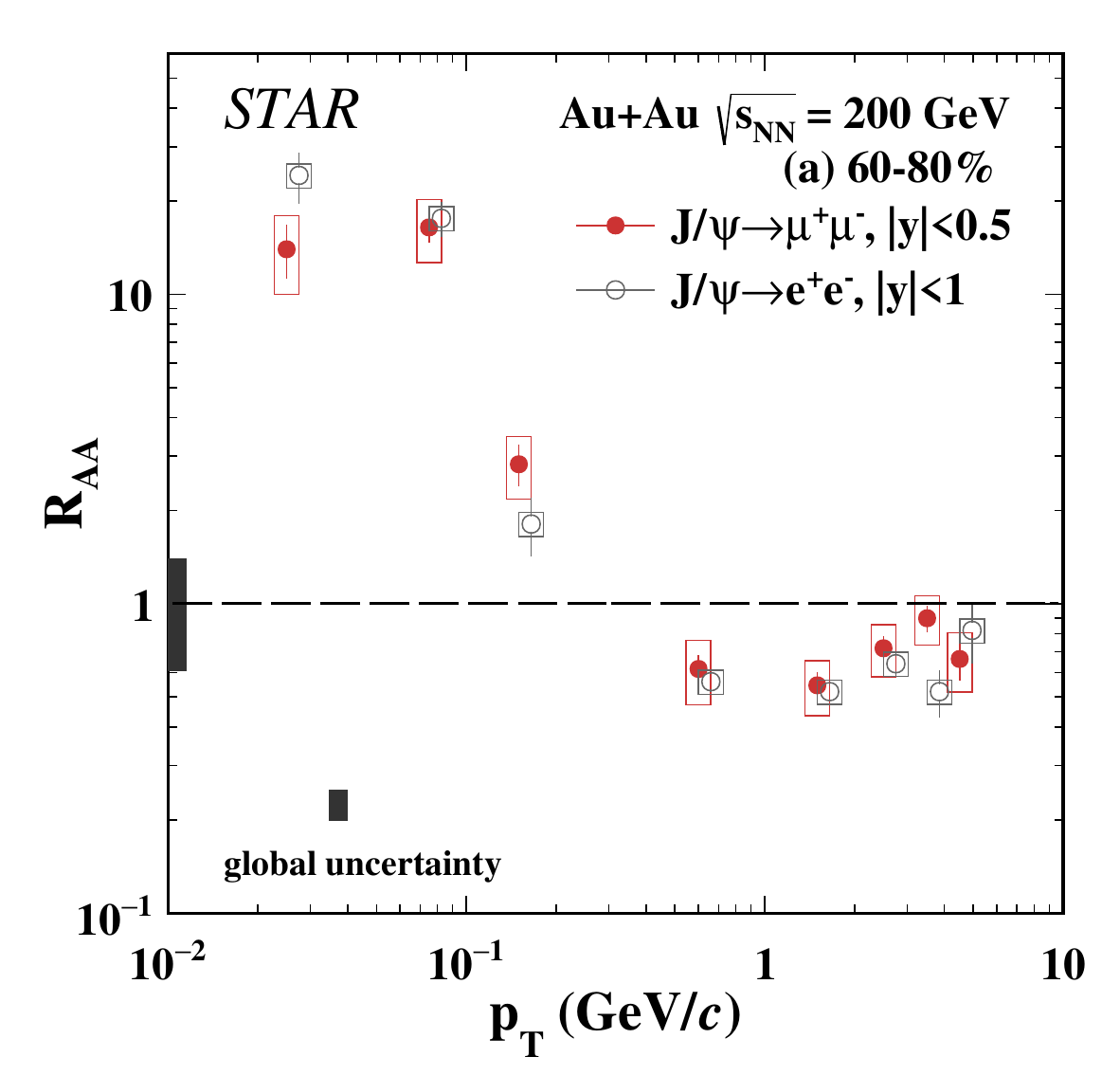}
}
\subfigure{
    \includegraphics[width=0.32\textwidth]{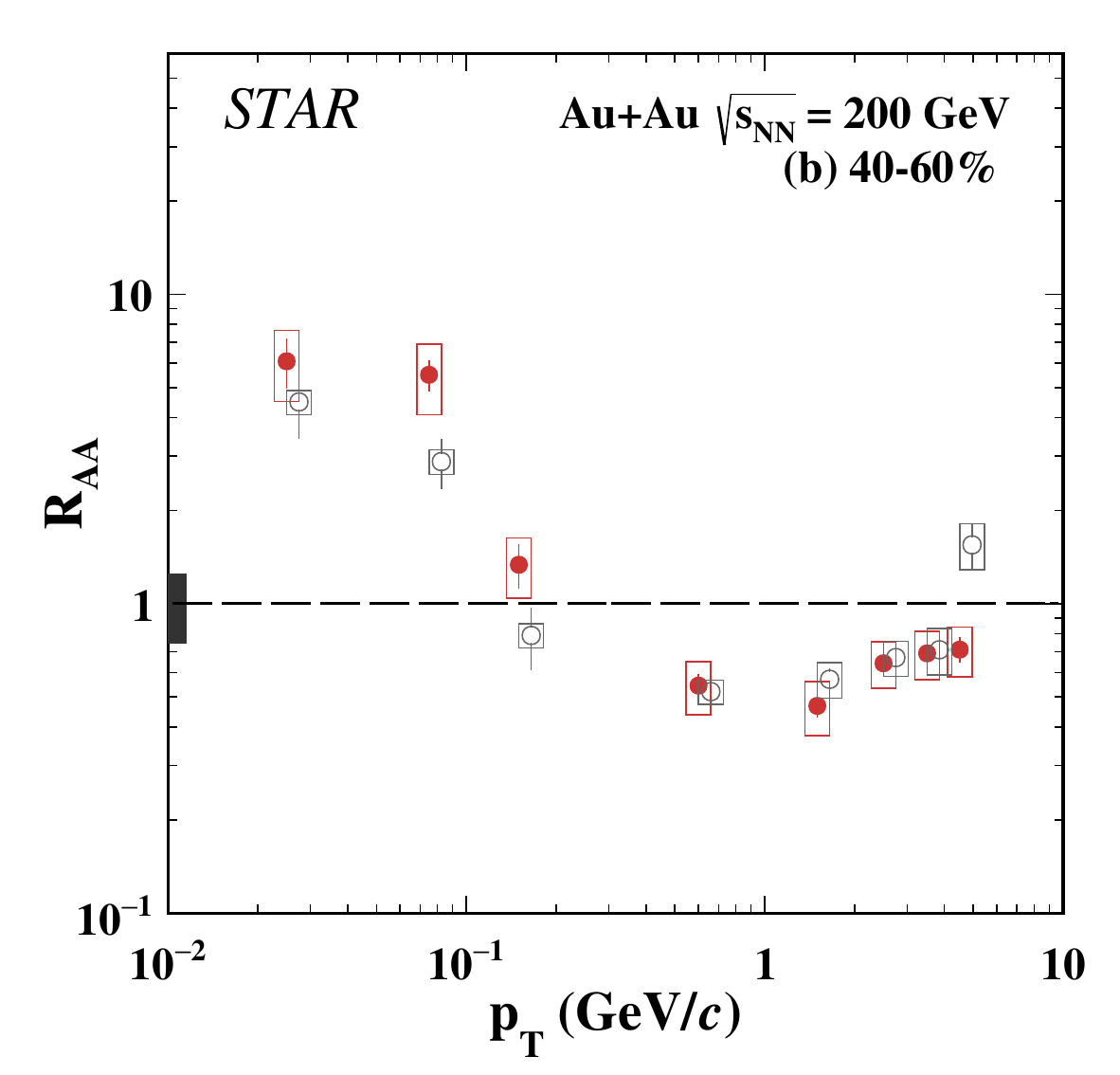}
}
\subfigure{
    \includegraphics[width=0.32\textwidth]{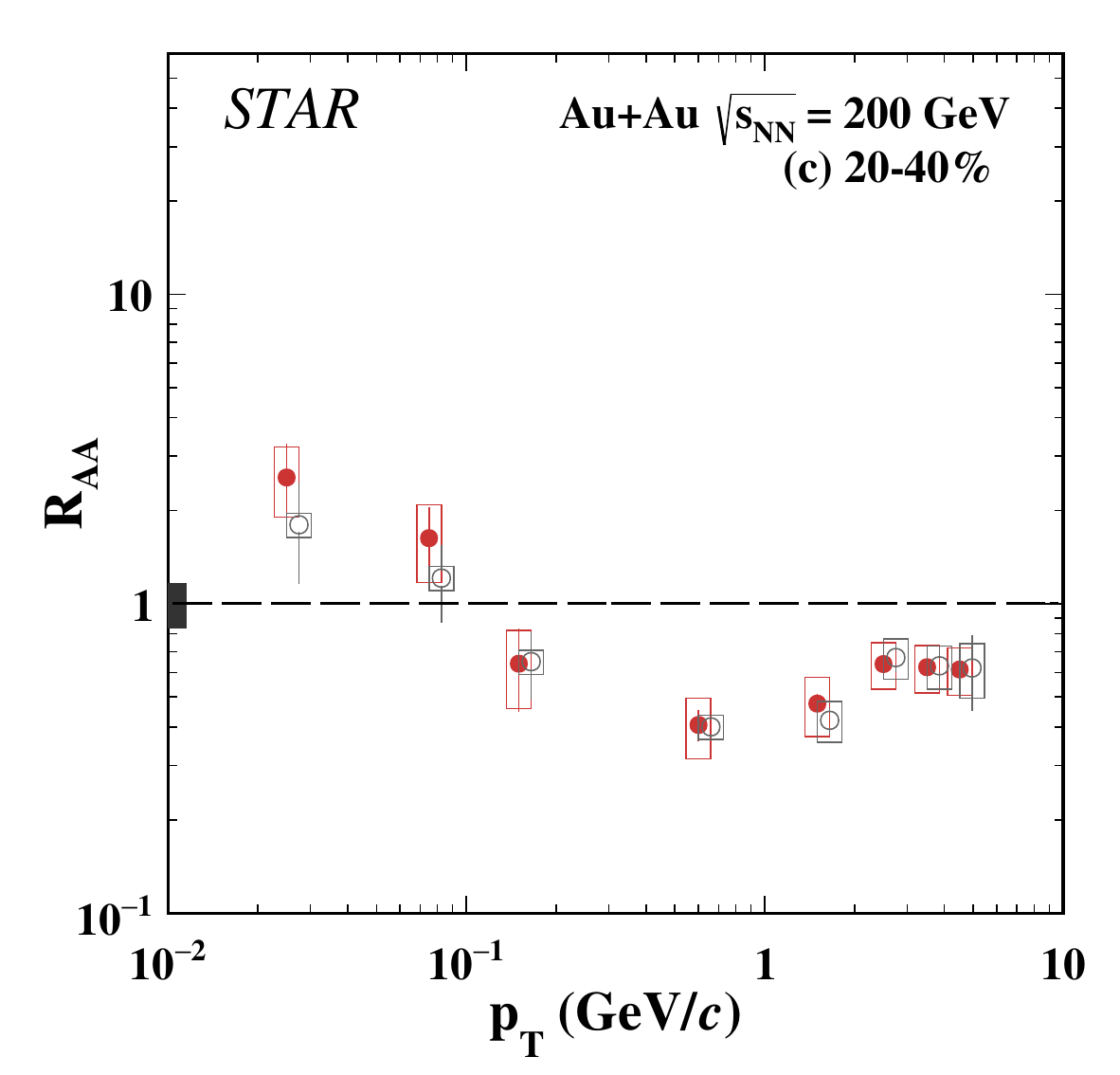}
}
\caption{\jpsi\ \raa\ as a function of \pT\ in \AuAu\ collisions at \sNN\ = 200 GeV measured through the dimuon channel and compared to similar measurements via the dielectron decay channel \cite{STAR:2019yox}. Data points of dielectron results have been horizontally shifted for clarity. The error bars depict the statistical uncertainties, while the boxes represent the systematic uncertainties. The shaded bands at unity show the global uncertainties, which include uncertainties in the \pp\ reference and $N_{\rm coll}$.}
\label{fig:raa}
\end{figure*}

Figure \ref{fig:raa} presents the \jpsi\ \raa\ as a function of \pT\ for centrality classes of 60-80\%, 40-60\%, and 20-40\%. Red markers denote the results from the current analysis, while grey markers show published results via the dielectron channel \cite{STAR:2019yox}. The new results show the same trend as the published ones within uncertainties. For \pT\ > 0.2 \gev, where hadronic production dominates, a suppression of the \jpsi\ production across all collision centrality classes is seen, which is attributed to combined cold and hot medium effects \cite{Zhao:2010nk, Liu:2009nb}. On the other hand, a significant enhancement in \jpsi\ yield is observed for \pT\ < 0.2 \gev\ in peripheral collisions relative to \pp\ collisions. The \raa\ values reach 14 $\pm$ 3 (stat.) $\pm$ 4 (syst.) and 16 $\pm$ 2 $\pm$ 4 for 0 < \pT\ < 0.05 and 0.05 < \pT\ < 0.1 \gev\ in the 60-80\% centrality class, which are comparable to the published dielectron channel results of 24 $\pm$ 5 $\pm$ 2 and 18 $\pm$ 2 $\pm$ 2 in the same \pT\ ranges and centrality class. Within these \pT\ ranges, the effects of cold and hot medium effects are expected to be small in peripheral collisions \cite{Liu:2009nb}. The coherent photon-nucleus cross section is expected to approximately  scale with the square of the nuclear charge ($Z^2$) which does not depend on centrality, while \ncoll\ decreases towards more peripheral collisions. Consequently, the \raa\ value in peripheral collisions is expected to be larger than those for semi-central collisions for coherent \jpsi\ production, as observed in Fig. \ref{fig:raa}. Therefore, the observed enhancement likely arises from additional coherent \jpsi\ production from photon-nucleus interactions.


\begin{figure}[htbp]
    \centering
    \includegraphics[width=0.95\hsize]{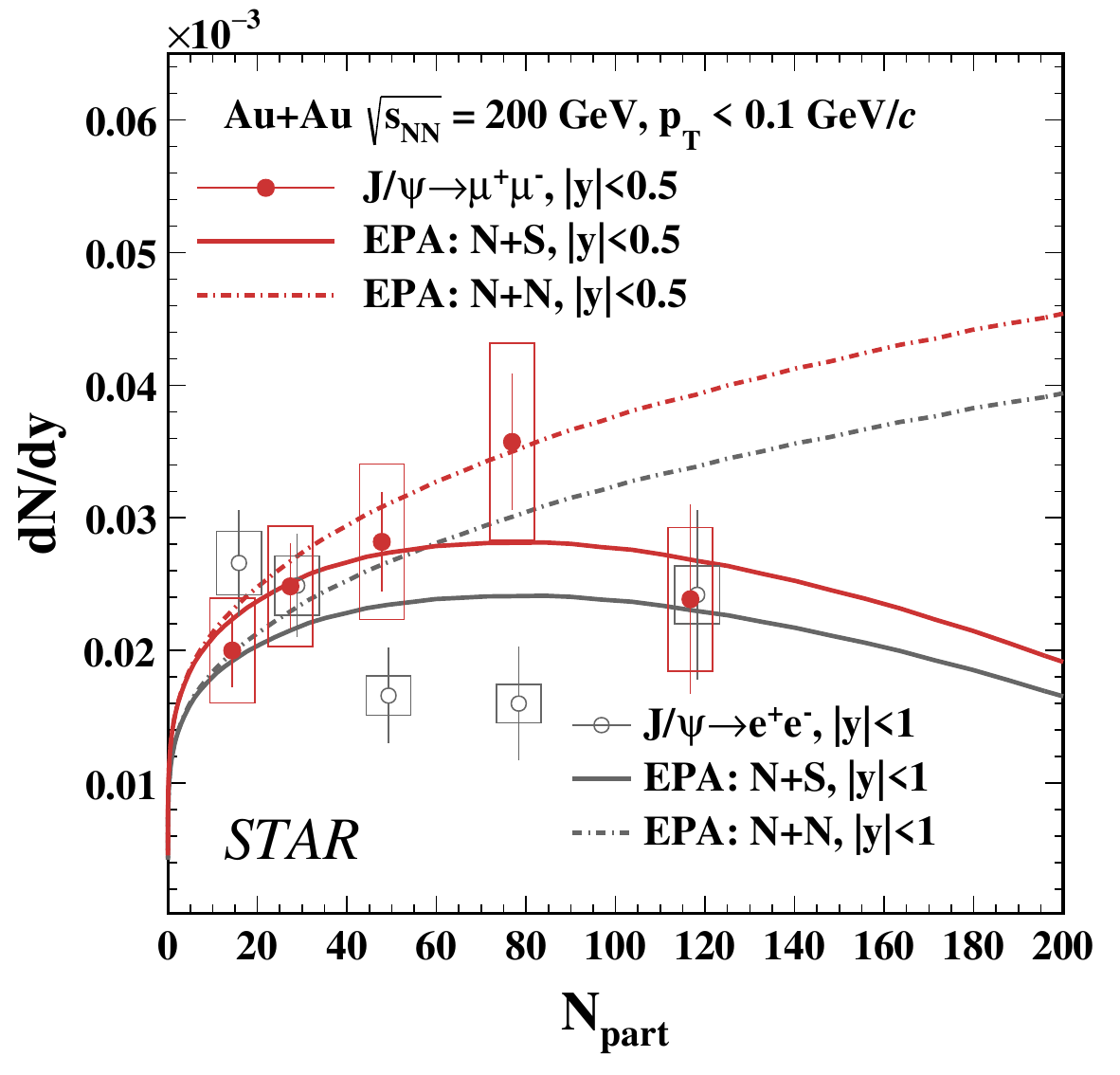}
    \caption{\pT-integrated excess \jpsi\ yield (\pT\ < 0.1 \gev) as a function of \npart\ in comparison with previous dielectron results \cite{STAR:2019yox} and EPA model calculations. Data points of dielectron results have been horizontally shifted for clarity. The error bars depict the statistical uncertainties, while the boxes represent the systematic uncertainties.
}
    \label{fig:cExcess}
\end{figure}

Figure \ref{fig:cExcess} shows the excess \jpsi\ yields, integrated over \pT\ < 0.1 \gev, as a function of the average number of participating nucleons (\npart) in each centrality class. To isolate the excess \jpsi\ yield, contributions from hadronic interactions, approximated by the extrapolation of Tsallis function fits (dashed lines in Fig. \ref{fig:invyield_pt}) were subtracted from the observed yield. The results from this analysis within $|y| < 0.5$ are shown as red markers in Fig. \ref{fig:cExcess}, while gray markers represent published results through the dielectron decay channel within $|y| < 1$ \cite{STAR:2019yox}. These yields were determined for centrality classes in increments of 10\% within the 30-80\% centrality range. The excess yields demonstrate no significant centrality dependence for the measured centrality classes within the uncertainties, as expected for coherent \jpsi\ production. Theoretical calculations of coherent \jpsi\ production, based on the EPA approach, for Au+Au collisions are also shown for comparison \cite{Zha:2018jin, Wang:2022jqe}. Compared to the reference, the model calculations used in this paper include updated descriptions of the nucleon distribution and nuclear structure. The models are compared across different rapidity ranges for the dimuon and dielectron results, exhibiting a rapidity dependence where the yield within $|y| < 0.5$ is higher than that within $|y| < 1$. This model incorporates the shadowing effect in nuclear parton distribution function that is consistent with the UPC results at RHIC kinematics \cite{PHENIX:2009xtn}. However, it does not account for any potential hot medium effects, even though they are expected to be small. Since quasi-real photon emission is expected to occur earlier than hadronic interactions, the entire nucleus is used as the photon emitter. On the other hand, two scenarios of either the entire nucleus (Nucleus+Nucleus, N+N) or only spectator nucleons (Nucleus+Spectator, N+S) in the other colliding nucleus as the Pomeron emitter are considered. Both scenarios are compatible with the dimuon data. The quantitative comparison summarized in Table~\ref{tab:epaComparison} gives smaller $\chi^2$ values for the N+S scenario in each channel and in their combined comparison. The N+S calculation is therefore slightly favored. It is worth noting that this model predicts a significant decrease in the coherent \jpsi\ yield towards central collisions for the N+S scenario and a clear increase for the N+N scenario. Future measurements in more central collisions will provide more discriminative power for the two scenarios.

\begin{table}[htbp]
\centering
\caption{Comparison of the excess \jpsi{} yields for $p_{\mathrm{T}}<0.1$ GeV/$c$ in 30--80\% centrality with the N+S and N+N predictions for the respective rapidity ranges of the two decay channels.}
\label{tab:epaComparison}
\small
\setlength{\tabcolsep}{4pt}
\begin{tabular}{lrrrr}
\toprule
 & \multicolumn{2}{c}{N+S} & \multicolumn{2}{c}{N+N} \\
Data sample & $\chi^2/\mathrm{ndf}$ & $p$ & $\chi^2/\mathrm{ndf}$ & $p$ \\
\midrule
Dimuon & $1.07/5$ & $0.956$ & $3.58/5$ & $0.611$ \\
Dielectron & $9.32/5$ & $0.0968$ & $20.35/5$ & $0.00107$ \\
Combined & $10.40/10$ & $0.406$ & $23.94/10$ & $0.00777$ \\
\bottomrule
\end{tabular}
\end{table}

\begin{figure}[htbp]
    \centering
    \includegraphics[width=0.95\hsize]{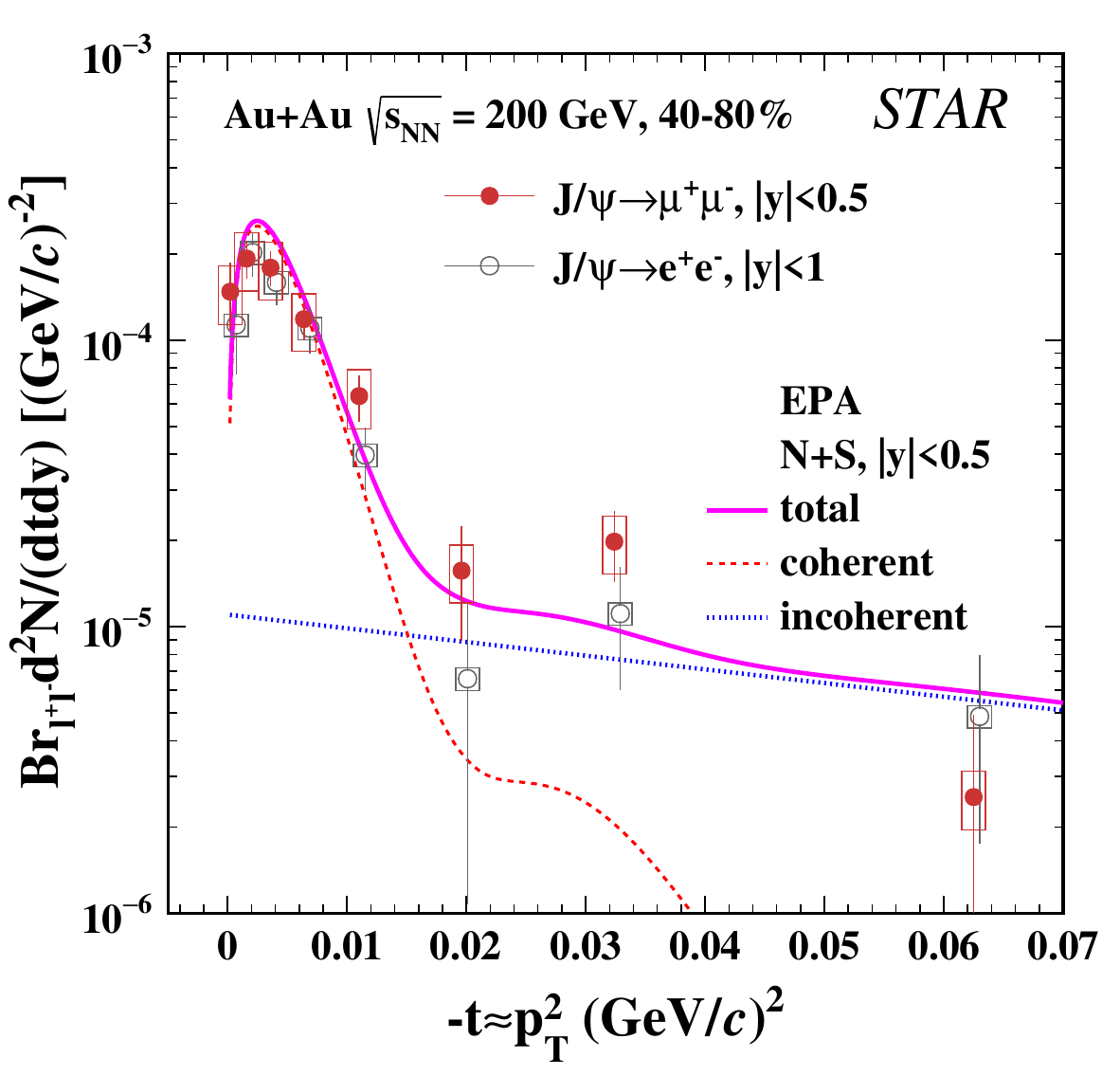}
    \caption{Excess \jpsi\ yield as a function of the negative momentum transfer squared $-\mathrm{t}\left(\approx p_{\mathrm{T}}^2\right)$ for the 40-80\% centrality class in \AuAu\ collisions, in comparison with previous dielectron measurements \cite{STAR:2019yox}. Data points are displaced horizontally for clarity. The error bars depict the statistical uncertainties, while the boxes represent the systematic uncertainties. The solid curve denotes the EPA calculation, based on the N+S scenario, of photoproduced \jpsi\ production, including contributions from both coherent and incoherent photoproduction.
    }
    \label{fig:ptsqua}
\end{figure}

The differential cross section $d\sigma/dt$ of photonuclear \jpsi\ production, with $t$ representing the negative momentum transfer squared $(-t \sim p_T^2)$, encodes information about the distribution of interaction sites in the transverse plane, which is closely related to the gluon distribution within the nucleus. Figure \ref{fig:ptsqua} shows the excess \jpsi\ yield as a function of \pTtwo\ for the 40-80\% centrality class. Here, the centrality classes are combined to increase statistics. Results from the current analysis are depicted as red markers, while gray markers represent published results through the dielectron decay channel \cite{STAR:2019yox}. The $-t$ distribution features a distinct peak and a tail, resembling the structure observed in \AuAu\ UPCs at \sNN\ = 200 GeV~\cite{STAR:2023vvb}. The peak at \pTtwo\ $\sim$ 0.002 (GeV/$c$)$^{2}$ suggests coherent photon-nucleus production, whereas the tail beyond 0.015 (GeV/$c$)$^{2}$ may arise from incoherent production. The model calculation~\cite{Zha:2018jin, Wang:2022jqe}, based on the N+S scenario, for the coherent and incoherent components of photoproduced \jpsi\ within $|y| < 0.5$ is also shown, which can describe data very well. A notable suppression at the lowest $p_T^2$ value could arise from destructive interference, as previously observed in UPCs for $\rho^{0}$ mesons \cite{STAR:2008llz}. Additionally, identifying the expected incoherent tail could enable the study of incoherent photon-nucleus production, which is directly related to the fluctuations of gluons in the nucleus and can also potentially be used for exploring nuclear deformation \cite{Mantysaari:2023prg}. However, the precision of the current analysis, even after being combined with published dielectron results, is insufficient for a detailed investigation of the incoherent component.

\section{Summary} \label{Sec:Summary}
In summary, we report the measurements of photo-induced \jpsi\ production through the dimuon decay channel in 20-80\%\ central hadronic \AuAu\ collisions at \sNN\ = 200 GeV, utilizing data collected in 2014 and 2016 by the STAR experiment. The measurements include the \jpsi\ invariant yield and nuclear modification factor as a function of \pT\ in the range of 0.02 < \pT\ < 6 \gev, as well as the \pTtwo\ and centrality dependence of the excess yield beyond hadronic production contribution for very low \pT\ \jpsi. Features of these measurements are seen to be consistent with published results through the dielectron channel \cite{STAR:2019yox}.

The invariant yields reveal significant enhancements within \pT\ < 0.2 \gev\ with respect to the expected hadronic contribution, especially for 60-80\% centrality. A suppression of \raa\ for \pT\ > 0.2 \gev\ is observed, attributed to the combined cold and hot medium effects, the latter of which is due to the presence of the QGP in these nuclear collisions. Notably, an enhancement of \raa\ above unity in the 60-80\% centrality class is observed, strongly suggesting that photon-induced production is also present in hadronic peripheral heavy-ion collisions, and dominates the production of very low \pT\ \jpsi.

We also present excess \jpsi\ yield beyond the hadronic production as a function of $-t$ ($\sim$ \pTtwo) in 40-80\% peripheral Au+Au collisions. The \pTtwo\ distribution shows features similar to those observed in UPCs, such as a peak consistent with coherent photon--nucleus production, an incoherent tail and destructive interference. Furthermore, we have measured the \pT-integrated photoproduced \jpsi\ yield as a function of collision centrality, and no significant centrality dependence is seen within uncertainties. These results are compared with model calculations based on the EPA, that the photon is emitted by the entire nucleus while the Pomeron is emitted by only spectator nucleons. Future high-precision measurements of very low \pT\ \jpsi\ production, especially those in central collisions, will provide additional insights for understanding photon-nuclear process in the environment of hadronic nuclear interactions.

\section{Acknowledgements}
We thank the RHIC Operations Group and SCDF at BNL, the NERSC Center at LBNL, and the Open Science Grid consortium for providing resources and support.  This work was supported in part by the Office of Nuclear Physics within the U.S. DOE Office of Science, the U.S. National Science Foundation, National Natural Science Foundation of China, Chinese Academy of Science, the Ministry of Science and Technology of China and the Chinese Ministry of Education, NSTC Taipei, the National Research Foundation of Korea, Czech Science Foundation and Ministry of Education, Youth and Sports of the Czech Republic, Hungarian National Research, Development and Innovation Office, New National Excellency Programme of the Hungarian Ministry of Human Capacities, Department of Atomic Energy and Department of Science and Technology of the Government of India, the National Science Centre and WUT ID-UB of Poland, German Bundesministerium f\"ur Bildung, Wissenschaft, Forschung and Technologie (BMBF), Helmholtz Association, Ministry of Education, Culture, Sports, Science, and Technology (MEXT), Japan Society for the Promotion of Science (JSPS), and Agencia Nacional de Investigacion y Desarrollo de Chile (ANID), Chile. 

\bibliography{wpref}

\end{document}